%% file: ifacconf.tex
\documentclass{ifacconf}

\usepackage{graphicx}      
\usepackage{natbib}        
\usepackage{amsmath}
\usepackage{microtype}
\usepackage{amssymb}
\usepackage{bm}
\usepackage{mathrsfs}
\usepackage{xcolor}
\usepackage{url}
\usepackage{float}
\usepackage[section]{placeins}
\newtheorem{theorem}{Theorem}

\newtheorem{assumption}{Assumption}
\newtheorem{definition}{Definition}
\newtheorem{remark}{Remark}
\newenvironment{proof}{\noindent\textit{Proof.}\ }{\hfill$\square$\par}
\begin{document}
\begin{frontmatter}

\title{Attack-Resilient Control of Autonomous Ground Vehicles Under Malicious FDI Attacks\thanksref{footnoteinfo}} 
\thanks[footnoteinfo]{This paper is supported by the U.S. Nuclear Regulatory Commission under award No.~31310025M0013.}


\author[First]{James Robinson} 
\author[First]{Xiayang Wang} 
\author[Second]{Caiwen Ding}
\author[First]{Shan Zuo}

\address[First]{University of Connecticut, 
   Storrs, CT 06269 USA (e-mail: james.2.robinson@uconn.edu, xiayang.wang@uconn.edu, shan.zuo@uconn.edu).}
\address[Second]{University of Minnesota, 
   Minneapolis, MN 55455, USA (e-mail: dingc@umn.edu)}

\begin{abstract}                

\input{Sections/Abstract}
\end{abstract}


\end{frontmatter}

\section{Introduction}
\input{Sections/Introduction}

\section{Preliminaries}
\subsection{Notation}
\vspace{-0.25cm}

\input{Sections/Section_2/preliminaries}
\subsection{Vehicle Model}
\vspace{-0.25cm}

\input{Sections/Section_2/Vehicle_Model}

\section{Problem Formulation}
\vspace{-0.25cm}
\input{Sections/Section_3/Problem_Formulation}

\section{Resilient Controller Design}

\input{Sections/Section_4/Controller_Design}

\section{Simulation Results}
\vspace{-0.25cm}

\input{Sections/section_5/Results}

\section{Conclusion}

\input{Sections/Conclusion}

\begin{ack}
This paper is supported by the U.S. Nuclear Regulatory Commission under award No.~31310025M0013.
\end{ack}

\bibliography{Sections/References}             
\end{document}

%% file: Sections/Abstract.tex
This paper introduces a new concept of resilient control Lyapunov function based quadratic program (RCLF-QP) framework that guarantees stabilization for nonlinear autonomous ground vehicles (AGVs) that may be subjected to a broad class of cyber attacks, including exponentially unbounded false data injection (EU-FDI) attacks on their control to input (C2A) channels. The proposed framework extends the standard robust CLF methodology and integrates a compensation term into the Lyapunov decrease condition with online real-time adaptation. This framework guarantees resilient stability, convergence, and operation without prior knowledge of the attack bounds, while the resulting controller enforces the decrease condition. A rigorous Lyapunov analysis establishes that the resulting closed-loop system guarantees resilient stability and convergence, with tracking errors remaining uniformly ultimately bounded (UUB) under a wide range of time-varying and unbounded FDI attacks.

%% file: Sections/Introduction.tex
\vspace{-0.25cm}

The increasing demands for secure and efficient vehicular technologies have stimulated significant research on autonomous ground vehicles (AGVs) \cite{chen2024autonomous, lopez2022simulation}. Reliable AGV operation requires controllers that maintain stability and performance despite uncertainty and adversarial disruptions.

Control Lyapunov functions (CLFs) provide a rigorous framework for stability analysis and feedback control synthesis for nonlinear systems \cite{nguyen2021robust}. A valid CLF establishes asymptotic stabilizability and facilitates continuous or optimization-based controllers with provable convergence properties \cite{efimov2002condition, barroso2023control}. Extensions such as input-to-state stability CLFs (ISS-CLFs) address model uncertainty and attacks \cite{barroso2023control}, parameter-varying dynamics \cite{zhao2025parameter}, and data-driven control \cite{clfslack2}. CLFs can also be embedded in online quadratic programs (CLF-QPs) to compute control inputs in real time while enforcing additional constraints \cite{garg2021robust}. CLF-QPs have been experimentally demonstrated under torque saturation \cite{galloway2015torque} and applied to unified locomotion and manipulation control \cite{ames2013towards}, with sufficient conditions for Lipschitz continuity of the resulting control established in \cite{morris2013sufficient}.

Despite these advances, existing ISS-, robust-, and adaptive CLF-based frameworks generally rely on bounded disturbances or attacks, often requiring prior knowledge of their bounds \cite{osinenko2022stochastic, liberzon2002universal, curtis2004complete, ren2004trajectory}. Such assumptions may not hold in hostile cyber-physical environments, where AGV actuator channels can be disrupted by false-data injection (FDI), replay, or denial-of-service attacks \cite{sun2023output}. In particular, time-varying attacks with unknown and potentially unbounded magnitudes can invalidate the guarantees provided by conventional robust CLF-based methods.

To address this limitation, this paper develops a resilient control Lyapunov function-based quadratic program (RCLF-QP) framework for nonlinear systems subject to unknown and potentially unbounded actuator attacks. The proposed framework augments the standard CLF formulation with an online dynamic compensation mechanism embedded directly into the Lyapunov stability condition. This integration enables real-time attack compensation and closed-loop stability analysis without requiring prior knowledge of attack bounds, including for attacks whose magnitudes may grow exponentially over time.

The main contributions are as follows:
\begin{itemize}
\item A novel RCLF-QP framework with online dynamic compensation for EU-FDI attacks on the C2A channel, extending conventional CLF-based control to unknown and potentially unbounded attacks without requiring prior knowledge of attack bounds.

\item A rigorous Lyapunov analysis establishing sufficient conditions for UUB under unbounded attacks and asymptotic stability under bounded attacks \cite{kolathaya2018input, garg2021robust}. Simulations on a kinematic bicycle model demonstrate improved bounded tracking performance over a nominal CLF-QP controller under aggressive actuator attacks.

\end{itemize}
\vspace{-0.25cm}

%% file: Sections/Section_2/preliminaries.tex
For $x\in\mathbb{R}^n$, $\|x\|$ denotes the Euclidean norm. A continuous function $\alpha:[0,a)\to[0,\infty)$ is of class $\mathcal{K}_{[0,a)}$ if it is strictly increasing and $\alpha(0)=0$; if $a=\infty$ and $\alpha(r)\to\infty$ as $r\to\infty$, then $\alpha\in\mathcal{K}_\infty$. An \emph{extended} class-$\mathcal{K}$ function $\alpha:(-b,c)\to\mathbb{R}$ is strictly increasing with $\alpha(0)=0$, denoted $\mathcal{K}_{(-b,c)}$ \cite{ames2017control,Li2023}.

%% file: Sections/Section_2/Vehicle_Model.tex
In this paper, we adopt the kinematic bicycle model from \cite{kong2015kinematic} for our numerical validation and its dynamics are described as follows,
\begin{subequations} \label{VehModel}
\begin{align}
\dot{X} &= v \cos(\theta + \beta) \label{VehModel:a} \\
\dot{Y} &= v \sin(\theta + \beta) \label{VehModel:b} \\
\dot{\theta} &= \frac{v}{l_r} \sin \beta \label{VehModel:c} \\
\dot{v} &= a \label{VehModel:d} \\
\beta &= \tan^{-1}\!\left( \frac{l_r}{l_f + l_r} \tan(\delta_f) \right) \label{VehModel:e}
\end{align}
\end{subequations}

\noindent where, $a$ is the acceleration at the vehicle's center of gravity (c.g.), and $\delta_f$ is the front steering input. $X$ and $Y$ give the c.g.\ position in an inertial frame, while $\theta$ is the vehicle orientation. $l_f$ and $l_r$ are the distances from the c.g.\ to the front and rear axles, and $\beta$ is the slip angle.

\begin{remark}: \label{Remark1}
    The kinematic and dynamic bicycle models are commonly used in research for autonomous driving. \cite{kong2015kinematic} demonstrated that the kinematic bicycle model is valid under small lateral acceleration, and $0.5\mu g$ is recommended to be a limitation for the validity of the model ($\mu$ is the friction coefficient and $g$ is gravitational acceleration). We assume the controller results in small accelerations in both the longitudinal and lateral directions, which are enforced as constraints in the optimal control problem in Section 4.
\end{remark}

As shown in \eqref{VehModel}, the kinematic model is a nonlinear control-affine system. For convenience, and consistent with \cite{kong2015kinematic}, a small slip angle $\beta$ is assumed, giving $\cos\beta \approx 1$ and $\sin\beta \approx \beta$. With this approximation, the model reduces to the following nonlinear affine form.

\begin{equation} \label{AffineModel}
\underbrace{
    \begin{bmatrix}
        \dot{X}\\
        \dot{Y}\\
        \dot{\theta}\\
        \dot{v}
    \end{bmatrix}
    }_{\dot{x}}
    =
    \underbrace{
	    \begin{bmatrix}
	        v \cos\theta\\
	        v \sin\theta\\
	        0\\
	        0
	    \end{bmatrix}
	    }_{f(x)}
	    +
	    \underbrace{
	    \begin{bmatrix}
	        0 & -v\sin\theta \\
	        0 & v\cos\theta\\
	        0 & \frac{v}{l_r}\\
	        1 & 0
	    \end{bmatrix}
	    }_{g(x)}
	    \underbrace{
	    \begin{bmatrix}
	        a\\
	        \beta
	    \end{bmatrix}
	    }_{u}
	\end{equation}

The affine model in \eqref{AffineModel}, with inputs $a$ and $\beta$, is used for controller design. The steering angle input $\delta_f$ can be recovered from \eqref{VehModel:e}.

%% file: Sections/Section_3/Problem_Formulation.tex
We consider the nonlinear control-affine system of the form:
\begin{equation} \label{SystemDynamics}
\dot{x} = f(x) + g(x)u^c,
\end{equation}
where $x \in \mathbb{R}^n$ is the system state and $u \in \mathbb{R}^m$ is the control input. $f(x)$ and $g(x)$ are locally Lipschitz. The C2A channel is corrupted by an unknown attack signal and can be described as
\begin{equation} \label{corrupSignal}
     u^c=u+\gamma^a(t),
\end{equation}
\noindent where $\gamma^a$ denotes the EU-FDI signal injected into the C2A channel.

For this nonlinear system, we study stability in the presence of maliciously injected signals. Stability is characterized using a CLF, whereby the system is deemed stable if there exists a control input that renders the Lyapunov function strictly decreasing along the closed-loop trajectories for all $t>0$. CLFs provide a constructive framework for controller design, enabling the synthesis of inputs for \eqref{SystemDynamics} that ensure convergence of system trajectories to the equilibrium point.

\begin{definition}[CLF \cite{Li2023}]
    Given the affine control system \eqref{SystemDynamics}, for a continuously differentiable function $V(x):\mathbb{R}^n \to \mathbb{R}$, it is said to be a valid CLF if there exists a control input $u \in U$, and an extended class-$\mathcal{K}$ 
function $\alpha$ such that for all $x \in X$ and $\forall t \in I(x_0)$ there is
    \begin{equation}\label{eq:clf_def}
    \begin{aligned}
        &\inf_{u \in U} \left[ L_f V(x) + L_g V(x)u + \alpha\big(V(x)\big) \right] \le 0
        \end{aligned}
    \end{equation}
where $L_fV(x) \triangleq \nabla V(x) \cdot f(x)$ and $L_gV(x) \triangleq \nabla V(x) \cdot g(x)$ denote the partial derivative of $V(x)$ along \eqref{SystemDynamics}.
\end{definition}

In nominal (attack-free) settings, CLFs guarantee asymptotic stability via continuous feedback or optimization-based controllers such as CLF-QPs. In practical systems, cyber attacks can degrade CLF conditions, and existing robust and ISS-CLFs can only handle bounded attacks. We study system stability under malicious cyber attacks modeled as \eqref{corrupSignal}. In particular, we consider a broad class of time-varying and potentially unbounded attacks, including polynomially growing and EU-FDI signals. To formalize this class, we introduce the notion of exponentially unbounded attack signals.
\begin{assumption} \label{Assumption1}
    The FDI attack signal on the C2A channel, denoted by $\gamma^a(t)$, is an EU-FDI signal. That is, its norm grows at most exponentially with time. For the convenience of mathematical stability analysis, we assume its growth characteristic is constrained by the following dynamic envelope:
     \begin{equation}
        \|\gamma^a(t)\| \le \bar{\gamma}^a e^{\bar{k}^a t}, \qquad \forall t \ge 0.
     \end{equation}
     where $\bar{\gamma}^a$ and $\bar{k}^a$ are positive constants.
 \end{assumption}
This exponential envelope is introduced as a conservative analytical bound, rather than an exact attack model, to capture a broad class of growth behaviors. To characterize stability under such conditions, we adopt the notion of UUB, which provides a practical stability guarantee by ensuring that system trajectories eventually remain within a bounded region despite the presence of attacks.
\begin{definition}[UUB \cite{khalil2002nonlinear}]
    The signal $x(t)$ is said to be UUB with the ultimate bound $b$ if there exist positive constants $b$ and $r_0$, independent of $t_0 \ge 0$, and for every $r \in (0,r_0)$ there is $T=T(r,b) \ge 0$, independent of $t_0$, such that
    \begin{equation}
        \|x(t_0)\| \le r \Rightarrow \|x(t)\| \le b,\quad \forall t \ge t_0+T.
    \end{equation}
\end{definition}
The control objective for the affine system in \eqref{AffineModel} is formalized by defining the tracking error between the system state and the desired state. Let $x_d$ denote the desired vehicle position. The state tracking error is defined as
\begin{equation} \label{StateError}
	    \varepsilon=x-x_d =
	    \begin{bmatrix}
	      X-X_d\\
	      Y-Y_d\\
	      \theta- \theta_d\\
	      v-v_d
	    \end{bmatrix} 
        .
\end{equation}
In the simulations, the desired terminal heading is selected as $\theta_d = 0$, and the corresponding dynamics of \eqref{StateError} can be expressed as
\begin{equation}
    \dot{\varepsilon}=f(\varepsilon) + g(\varepsilon)u.
\end{equation}
\begin{remark}: \label{Remark2}
    In this work $x_d$ is considered to be a fixed position, and hence its derivative is zero, causing it to vanish from the error dynamics. However, this assumption is not restrictive. The analysis can be extended to the case where $x_d=x_d(t)$ is time-varying, making the result applicable to general tracking problems.
\end{remark}
The following quadratic Lyapunov candidate function is considered to drive the state error in \eqref{StateError} to zero:
\begin{equation} \label{LyapunovCandidate}
    V(\varepsilon)=\frac{1}{2} \varepsilon^\top P \varepsilon
\end{equation}
where $P \in \mathbb{R}^{n\times n}$ is a symmetric positive-definite matrix.

%% file: Sections/Section_4/Controller_Design.tex
After introducing the vehicle model and attack model, this section presents a resilient control law and stability-critical controller design. During transit, the AGV is subject to human-imposed and physical constraints; however, the focus here is on maintaining stability under cyber attacks, and thus higher-level environmental and regulatory interactions are omitted. Building upon the constraints established in Assumption 1, the section details the design of the RCLF-QP control framework. The primary objective is to construct a RCLF-QP controller that incorporates a compensational signal to counteract malicious, unknown, and unbounded attacks through real-time online adaptation. By formulating the RCLF as an affine constraint within a QP-based optimization problem, the framework establishes a systematic and extensible resilient layer capable of effectively neutralizing adversarial EU-FDI attacks.

Considering the attacked system represented by \eqref{corrupSignal} \& \eqref{SystemDynamics}, we augment the conventional CLF condition with the proposed attack compensation term and consider the following Lyapunov inequality for the attacked system:
\begin{equation}\label{resilient_clf_constraint}
   L_fV(\varepsilon(t)) + L_gV(\varepsilon(t))\,u  + \sigma^a(t) \le -c\,V(\varepsilon(t)),
\end{equation}
where the compensational signal $\sigma^a(t)$ is designed as
\begin{subequations} \label{CompensationEquations}
    \begin{align}
        \sigma^a(t) &= \frac{\|L_gV(\varepsilon(t))\|^2} {\| L_gV(\varepsilon(t)) \| + e^{-\Phi t^2}}\, e^{\varrho(t)}, \label{CompensationEquations:a} \\[2ex]
        \dot{\varrho}(t) &= \alpha \| L_gV(\varepsilon(t)) \|. \label{CompensationEquations:b} 
    \end{align}
\end{subequations}
where $\alpha>0$ is a design constant. This mechanism dynamically regulates the attack-compensation term via an online gain scheduling law, enabling the controller to counteract time-varying and potentially unbounded adversarial inputs.
Also $\Phi>0$, so $e^{-\Phi t^2}$ monotonically decreasing function satisfying
$\lim_{t\to\infty}e^{-\Phi t^2}\times \bar{\gamma}^a e^{\bar{k}^a t}=0$. This term acts as a vanishing regularization
signal that prevents singular behavior when $\| L_gV(\varepsilon(t)) \|$ becomes small during
transient phases.

The resilient control input is computed by solving the following RCLF-QP, where all control objectives are unified and enforced through a single Lyapunov function \eqref{LyapunovCandidate}

\begin{equation}
    \begin{aligned}
        u^* &= \arg\min_{u\in\mathcal U}\ \frac{1}{2}u^\top H(\varepsilon)u\\
        \text{s.t.}\quad & L_fV(\varepsilon(t)) + L_gV(\varepsilon(t))\,u + \sigma^a(t) \le -c\,V(\varepsilon(t)).
    \end{aligned}
\end{equation}
where $H(\varepsilon)$ is a positive-definite matrix.

\begin{remark}
The proposed RCLF-QP is a convex quadratic program, since the objective function is quadratic and the RCLF constraint is affine in the control input. Such structures are well studied in optimization and control, and can be solved efficiently using standard numerical solvers. In particular, CLF-based quadratic programs have been shown to admit fast online implementations, making them suitable for real-time control applications \cite{wang2011fast,ames2017control}. In the implementation presented in this work, the QP is solved online at each control update using the OSQP quadratic programming solver. Other standard convex QP solvers, such as qpOASES, CVXGEN, Gurobi, and MOSEK, could also be employed.
\end{remark}

\begin{theorem} \label{therom1}
    Consider the attacked system $\dot{x} = f(x) + g(x)u^c$ and given assumption \ref{Assumption1}. By using the proposed RCLF-QP framework, if there exists a control input $u(x,t)\in\mathcal{U}\subset\mathbb{R}^m$ such that the RCLF constraints in \eqref{resilient_clf_constraint} is satisfied, then the error defined in \eqref{StateError} is guaranteed to remain UUB for all time.
\end{theorem}

\begin{proof}
Substituting \eqref{StateError} and \eqref{corrupSignal} into \eqref{SystemDynamics} yields the attacked error dynamics
\begin{equation}
\label{eq:error_dynamics_proof}
\dot{\varepsilon(t)}
=
f(\varepsilon(t))+g(\varepsilon(t))u(t)+g(\varepsilon(t))\gamma^a(t).
\end{equation}
Based on the Lyapunov candidate \eqref{LyapunovCandidate}, its derivative along the trajectories of \eqref{eq:error_dynamics_proof} is
\begin{equation}
\label{eq:Vdot_proof}
\dot V(\varepsilon(t))
=
L_fV(\varepsilon(t))+L_gV(\varepsilon(t))u(t)+L_gV(\varepsilon(t))\gamma^a(t),
\end{equation}
where based on \eqref{LyapunovCandidate}, we have
\[
\nabla V(\varepsilon)=P\varepsilon 
\xrightarrow{}
L_gV(\varepsilon)=\nabla V(\varepsilon)^\top g(\varepsilon)
=\varepsilon^\top P\,g(\varepsilon).
\]

Using the resilient CLF constraint \eqref{resilient_clf_constraint} together with \eqref{eq:Vdot_proof}, we obtain
\begin{equation}
\label{eq:Vdot_after_RCLF}
\dot V(\varepsilon(t))
\le
-cV(\varepsilon(t))
+L_gV(\varepsilon(t))\gamma^a(t)
-\sigma^a(t).
\end{equation}
Substituting the compensation law \eqref{CompensationEquations:a} into \eqref{eq:Vdot_after_RCLF} and applying the Cauchy--Schwarz inequality gives

\begin{equation}
\label{eq:Vdot_bound_1}
\begin{aligned}
\dot V(\varepsilon(t))
&\le -cV(\varepsilon(t))
   +L_gV(\varepsilon(t))\gamma^a(t) \\
&\quad
-\frac{\|L_gV(\varepsilon(t))\|^2 e^{\varrho(t)}}
{\|L_gV(\varepsilon(t))\|+e^{-\Phi t^2}} \\
&\le -cV(\varepsilon(t))
   +\|L_gV(\varepsilon(t))\|\,\|\gamma^a(t)\| \\
&\quad
-\frac{\|L_gV(\varepsilon(t))\|^2 e^{\varrho(t)}}
{\|L_gV(\varepsilon(t))\|+e^{-\Phi t^2}} .
\end{aligned}
\end{equation}
Rearranging the last two terms yields
\begin{equation}
\label{eq:Vdot_bound_2}
\begin{aligned}
\frac{\|L_gV(\varepsilon(t))\|}{\|L_gV(\varepsilon(t))\|+e^{-\Phi t^2}}
\Big(&\|L_gV(\varepsilon(t))\| \\
&\times\big(\|\gamma^a(t)\|-e^{\varrho(t)}\big)
+e^{-\Phi t^2}\|\gamma^a(t)\|
\Big)
\end{aligned}
\end{equation}

Therefore, to ensure $\dot V(\varepsilon(t))\le -cV(\varepsilon(t))$, it suffices that
\begin{equation}
\label{eq:dominance_condition}
\|L_gV(\varepsilon(t))\|
\big(
e^{\varrho(t)}-\|\gamma^a(t)\|
\big)
\ge
e^{-\Phi t^2}\|\gamma^a(t)\|.
\end{equation}

By Assumption~\ref{Assumption1}, the attack satisfies $\|\gamma^a(t)\|\le \bar c\,e^{\bar k t}$, for some constants $\bar c\ge 0$ and $\bar k\ge 0$. Hence, $e^{-\Phi t^2}\|\gamma^a(t)\|
\le \bar c\,e^{-\Phi t^2+\bar k t}$ decays to 0 as  $t\to\infty$. Next, define the set $\Upsilon_\delta
:=\{\varepsilon:\|L_gV(\varepsilon)\|\le \delta\}$, where $\delta>0$ is chosen so that $\alpha\delta>\bar k$. Outside $\Upsilon_\delta$, one has $\|L_gV(\varepsilon(t))\|>\delta$, and by the adaptive law \eqref{CompensationEquations:b},
\[
\dot{\varrho}(t)
=
\alpha\|L_gV(\varepsilon(t))\|
\ge
\alpha\delta
>
\bar k.
\]

Therefore, for all trajectories evolving outside $\Upsilon_\delta$, the growth rate of $\varrho(t)$ exceeds that of the exponential attack bound $\bar c e^{\bar k t}$. Consequently, there exists a finite time $t_1>0$ such that for all $t\ge t_1$ and all $\varepsilon(t)\notin \Upsilon_\delta$,
\begin{equation}
\label{eq:eventual_domination}
e^{\varrho(t)}>\bar c\,e^{\bar k t}\ge \|\gamma^a(t)\|.
\end{equation}
As a result, for all $t\ge t_1$ and all $\varepsilon(t)\notin \Upsilon_\delta$, the dominance condition \eqref{eq:dominance_condition} holds. Hence, from \eqref{eq:Vdot_bound_2},
\begin{equation}
\label{eq:Vdot_negative_outside}
\dot V(\varepsilon(t))\le -cV(\varepsilon(t)),
\qquad
\forall\, t\ge t_1,\ \varepsilon(t)\notin \Upsilon_\delta.
\end{equation}

It remains to relate $\Upsilon_\delta$ to a compact neighborhood of the origin. Considering that $g(\varepsilon)$ is locally Lipschitz, and since the origin is an equilibrium of the nominal error dynamics, $g(0)=0$. Therefore, there exists a Lipschitz constant $l_g>0$ such that
\[
\|g(\varepsilon)-g(0)\|
\le
l_g\|\varepsilon\|.
\]
Using $L_gV(\varepsilon)=\varepsilon^\top P\,g(\varepsilon)$ and the induced matrix norm, we obtain
\begin{equation}
\label{eq:LgV_bound_x}
\|L_gV(\varepsilon(t))\|
\le
\|P\|\,\|\varepsilon(t)\|\,\|g(\varepsilon(t))\|
\le
\|P\|l_g\|\varepsilon(t)\|^2.
\end{equation}
Thus, the set $\Upsilon_\delta$ corresponds to a neighborhood of the origin. In particular, there exists a compact set
\begin{equation}
\label{eq:compact_ball}
\Omega
:=
\{\varepsilon \in \mathbb{R}^n:\|\varepsilon\|\le \varepsilon_0\},
\end{equation}
for some $\varepsilon_0>0$, that characterizes the ultimate bound of the system trajectories.

Therefore, \eqref{eq:Vdot_negative_outside} implies that $\dot V(\varepsilon(t))$ is strictly negative outside the compact set $\Omega$ for all $t\ge t_1$. By standard Lyapunov arguments and LaSalle’s invariance principle \cite{lasalle1976stability}, the error trajectories are uniformly ultimately bounded, and the state converges to a neighborhood of the origin contained in $\Omega$. Moreover, if the attack signal is bounded, the same dominance argument holds globally without requiring growth-rate comparison against an unbounded exponential term, and asymptotic stability follows as a special case.
\end{proof}

%% file: Sections/section_5/Results.tex
Having introduced the resilient control framework and the corresponding RCLF-QP controller, in this section the overall effectiveness of the proposed controller is evaluated through numerical simulations. In order to effectively demonstrate the resilience provided by the RCLF-QP controller, we compare our methodology to a conventional CLF-QP controller. 

The simulations are conducted using the physical parameters detailed in Table \ref{Table1} and are executed over a 30 s horizon with a sampling period of 0.02 s (50 Hz). To test the resilience of the proposed RCLF-QP framework, we inject different adversarial attack signals into the C2A channel, as defined in \eqref{corrupSignal}.

\begin{table}[!h]
\centering
\caption{Vehicle parameters \cite{he2021rule}}
\label{Table1}
\small
\renewcommand{\arraystretch}{1.2} 
\setlength{\tabcolsep}{8pt} 
\begin{tabular}{|c|c|}
\hline
Parameters & Value \\
\hline
$l_f$ & $1.11\,\mathrm{m}$ \\
\hline
$l_r$ & $1.74\,\mathrm{m}$ \\
\hline
$l_{fc}$ & $2.15\,\mathrm{m}$ \\
\hline
$l_{rc}$ & $2.77\,\mathrm{m}$ \\
\hline
$w_{lc}$ & $0.93\,\mathrm{m}$ \\
\hline
$w_{rc}$ & $0.93\,\mathrm{m}$ \\
\hline
\end{tabular}
\end{table}

As discussed in Remark \ref{Remark1}, we apply constraints on the system's input to satisfy the requirement of the kinematic bicycle model and the physical limitations of the vehicle, which are shown in Table~\ref{Table2}

\begin{table}[H]
\centering
\caption{Restrictions on Input Constraints \cite{he2021rule}}
\label{Table2}
\begin{tabular}{lcccc}
\hline
 & $\beta$ & $\dot{\beta}$ & $a$ & $a_y$ \\
\hline
maximum & $15^\circ$  & $15^\circ/\mathrm{s}$  & $0.3g$  & $0.3g$ \\
minimum & $-15^\circ$ & $-15^\circ/\mathrm{s}$ & $-0.3g$ & $-0.3g$ \\
\hline
\end{tabular}
\end{table}

We consider three different test scenarios: Case A, nominal operation without attack using conventional CLF-QP; Case B, EU-FDI attacks on the C2A channel using conventional CLF-QP; and Case C, EU-FDI attacks on the C2A channel using the proposed RCLF-QP. The attack signal used in the simulation are described in \eqref{eu_attack}, and the following figures illustrate the resulting closed-loop performance. For each case, we report the vehicle trajectory and the X \& Y position-error, so that the three operating conditions can be compared using the same set of figures.
\begin{equation} \label{eu_attack}
     \gamma^{a} =
        \begin{bmatrix}
        3.9 e^{0.08t} \\[2pt]
        -2.5 e^{0.35t}
    \end{bmatrix} \\[8pt]
\end{equation}

To evaluate the controller beyond the conventional bounded attack setting, we consider a broad class of C2A-channel FDI attacks whose magnitudes may grow with time. The exponentially unbounded FDI model is adopted as a conservative envelope because it can cover bounded attacks, polynomially growing attacks, and exponentially growing attacks as special cases. Therefore, by designing the compensation mechanism for the EU-FDI case, the proposed RCLF-QP framework is also applicable to less aggressive bounded and polynomially unbounded cyber attacks. The following attack profile is selected as a severe EU-FDI case to stress-test the proposed controller \cite{rajabinezhad2025lyapunov,yiWang2025,rajabinezhad2026unified}.

\begin{figure}[!t]
    \centering
    \includegraphics[width=0.80\linewidth]{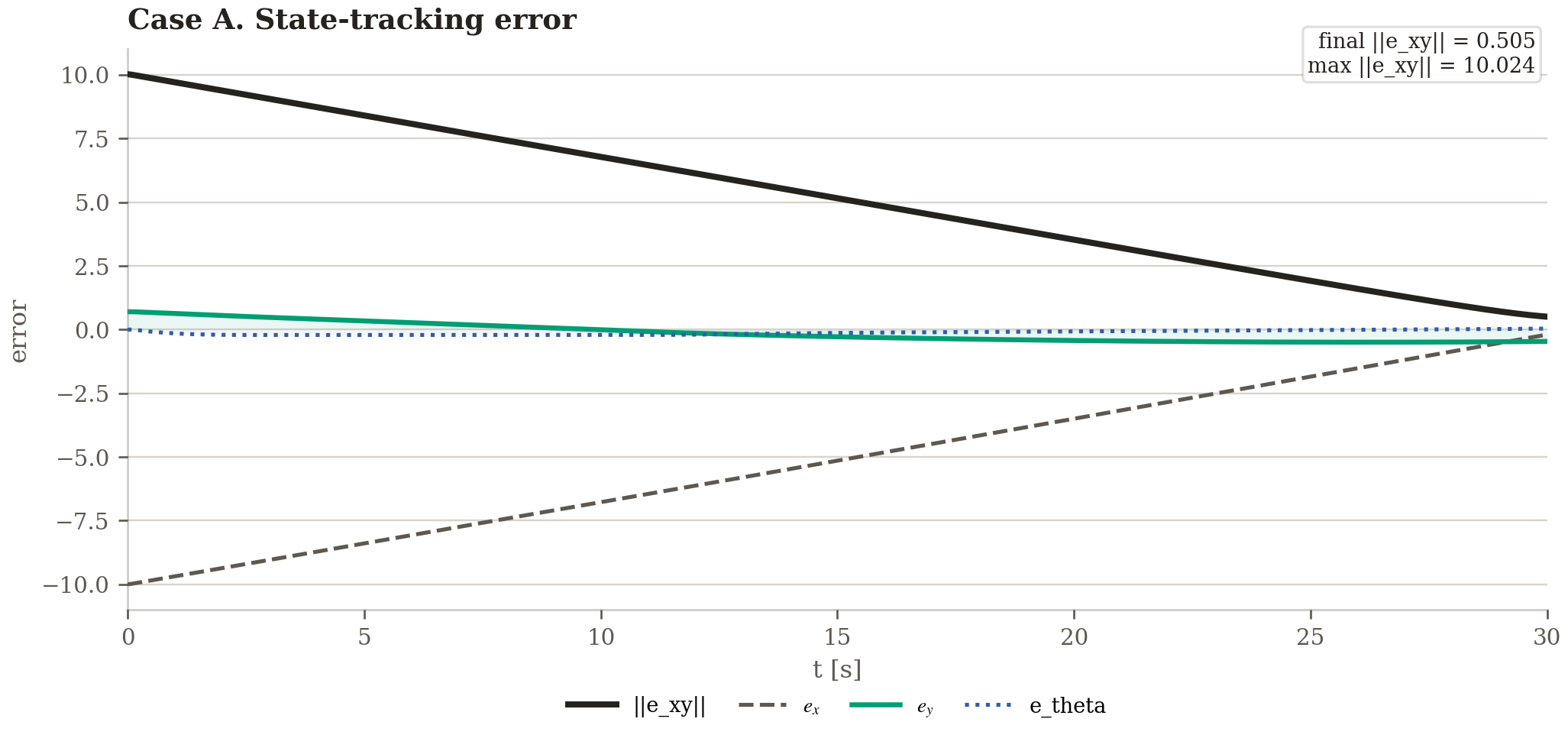}
    \caption{Case A: longitudinal error $e_X$, lateral error $e_Y$, and planar tracking-error norm $\lVert e_{xy}\rVert$ versus time under nominal operation using conventional CLF-QP. All error measures converge to zero under nominal closed-loop operation.}
    \label{fig:baseline_lyapunov1}
\end{figure}

Figure~\ref{fig:baseline_lyapunov1} shows the nominal closed-loop response for Case A. The conventional CLF-QP controller remains feasible throughout the simulation. The longitudinal and lateral position errors converge to zero, indicating stable nominal closed-loop tracking performance.


\begin{figure}[!t]
    \centering
    \includegraphics[width=0.80\linewidth]{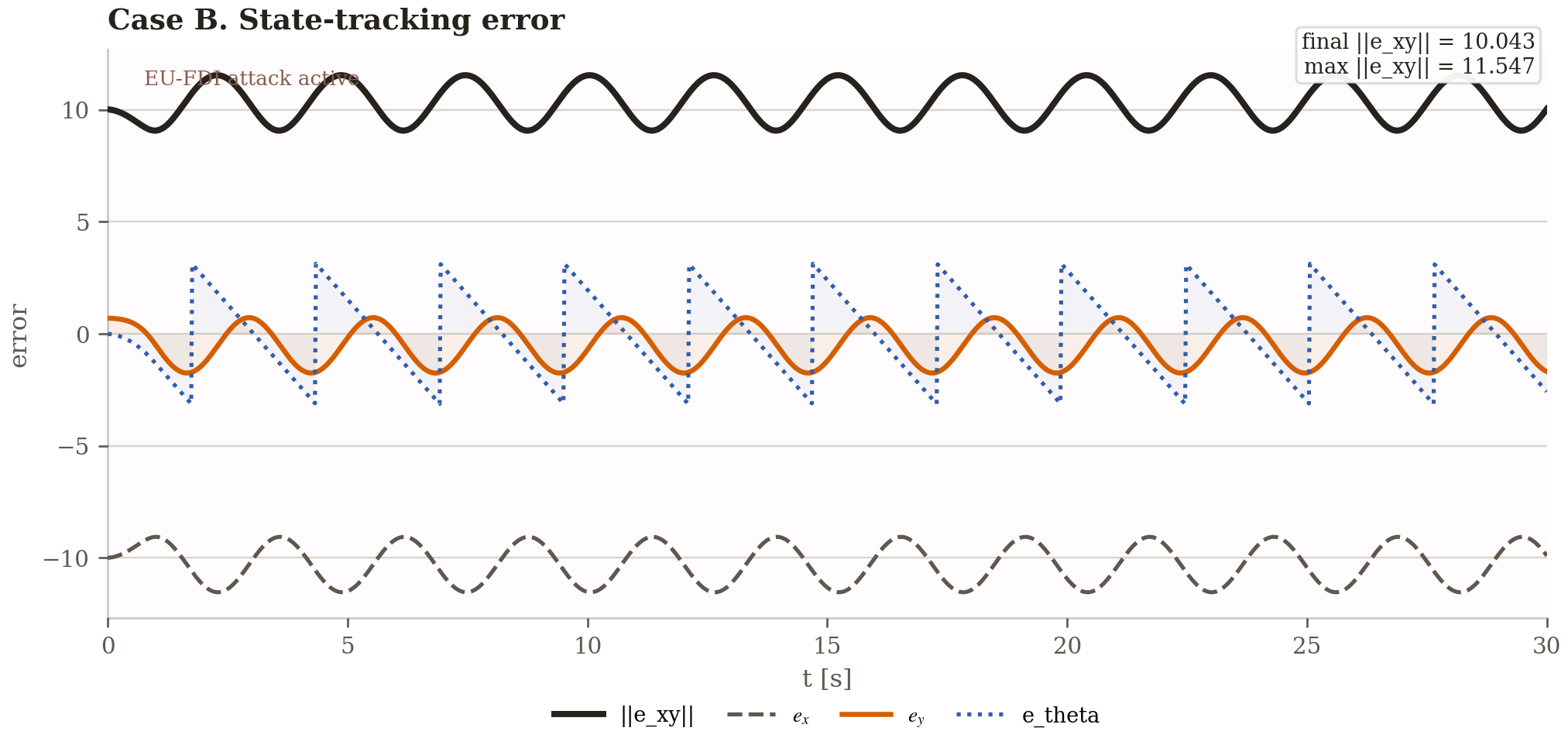}
    \caption{Case B: longitudinal error $e_X$, lateral error $e_Y$, and planar tracking-error norm $\lVert e_{xy}\rVert$ under EU-FDI attacks using conventional CLF-QP controller. The errors remain oscillatory and bounded away from zero throughout the simulation.}
    \label{fig:attack_tracking_errors}
\end{figure}

When the EU-FDI attack is applied to Case B using conventional CLF-QP, without the resilient compensation mechanism, controller performance degrades substantially. As shown in Figure~\ref{fig:attack_tracking_errors}, the position-error components become oscillatory, and the planar tracking-error norm remains elevated. These results indicate that the conventional CLF-QP controller alone cannot maintain acceptable tracking performance under exponentially growing C2A attacks.


\begin{figure}[!t]
    \centering
    \includegraphics[width=0.80\linewidth]{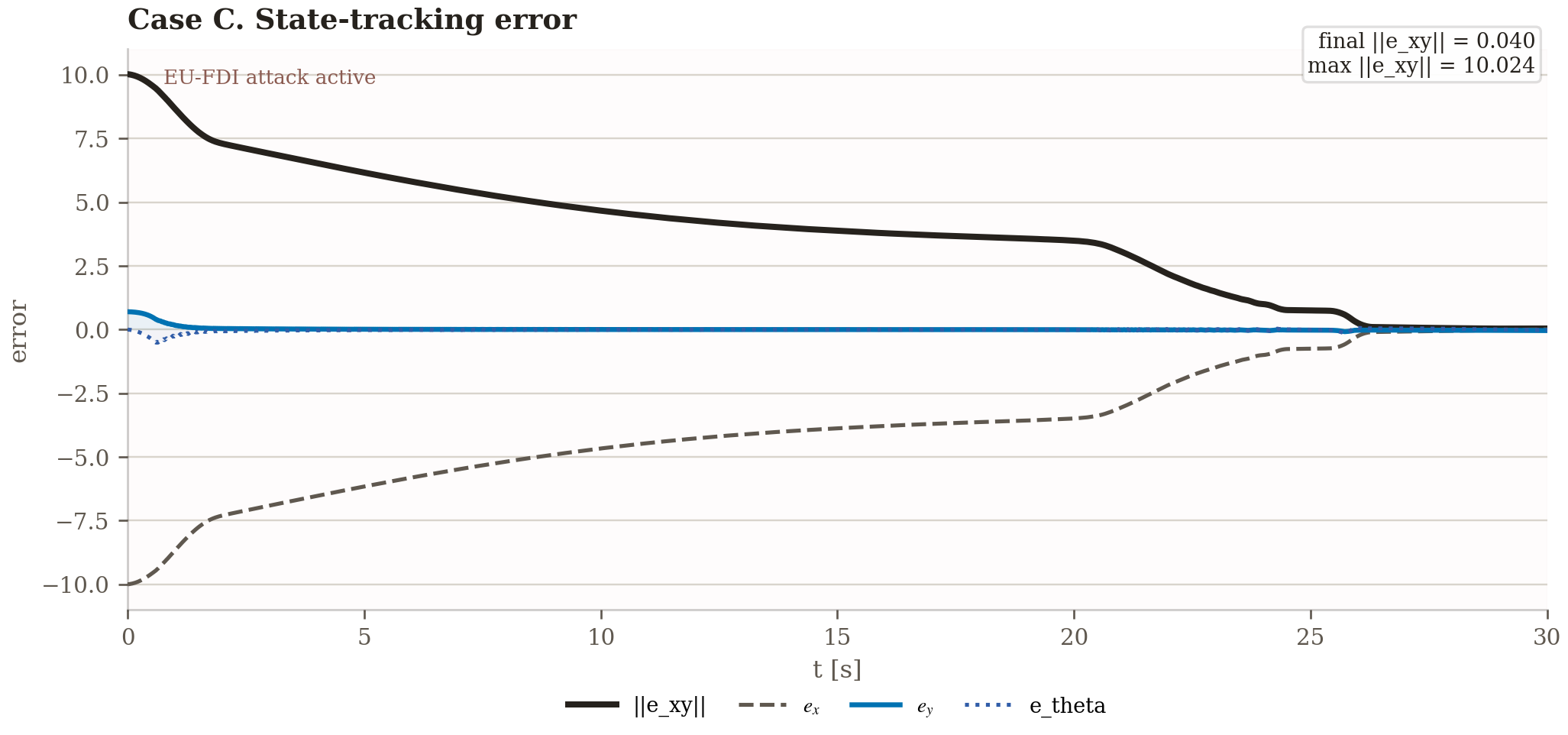}
    \caption{Case C: longitudinal error $e_X$, lateral error $e_Y$, and planar tracking-error norm $\lVert e_{xy}\rVert$ under EU-FDI attacks using proposed RCLF-QP controller. All error measures are driven close to zero despite the injected C2A attacks.}
    \label{fig:comp_tracking_errors}
\end{figure}

Case C employs the proposed RCLF-QP controller, which incorporates the resilient compensation mechanism. Figure~\ref{fig:comp_tracking_errors} show that the RCLF-QP controller restores near-nominal behavior. The vehicle returns to the goal neighborhood, and the planar tracking-error norm decreases to 0.133 m. Overall, these simulations demonstrate that the RCLF-QP controller improves resilience against EU-FDI attacks on C2A channel.


Overall, these simulation results are consistent with the theoretical analysis in Theorem \ref{therom1}. In particular, despite the exponentially growing actuator attacks, the tracking errors remain confined to a neighborhood of the desired equilibrium, illustrating the UUB behavior established by the proposed Lyapunov analysis.



\subsection{Supplementary Case Studies}
\vspace{-0.25cm}
To complement the evaluation, we conducted an additional attack-profile study under the same 30~s horizon, sampling period, and controller tuning.

Case Study~I evaluates the conventional CLF-QP controller under nominal operation and a sinusoidal attack, $g(t)=\sin(2t)$, while Case Study~II evaluates the proposed RCLF-QP controller under four representative attack profiles:
\begin{equation}
g(t)\in
\{
\sin(2t),;
0.1t+2,;
0.1t^2+3,;
0.1e^{0.1t}+3
\},
\end{equation}
spanning bounded oscillatory, linearly growing, polynomially growing, and exponentially growing disturbances, respectively.

The results highlight two key findings. First, the conventional CLF-QP controller is highly sensitive to persistent actuator corruption: under the sinusoidal attack, its final planar tracking error increases from 0.0002~m under nominal operation to 18.2115~m, indicating substantial tracking degradation even for a bounded oscillatory disturbance. Second, the proposed RCLF-QP controller substantially improves performance across all four attack profiles, yielding final planar tracking errors of 3.7456~m, 3.4577~m, 1.6254~m, and 4.8510~m under the sinusoidal, affine, quadratic, and exponential attacks, respectively. The best performance is achieved under the quadratic attack, while the exponential profile is the most demanding. Overall, these results demonstrate that the RCLF-QP controller consistently outperforms the uncompensated conventional CLF-QP controller and preserves resilient tracking across bounded and increasingly growing attack profiles.
\begin{table}[H] 
\centering
\caption{Supplementary attack-profile summary}
\label{tab:additional_attack_cases}
\small
\setlength{\tabcolsep}{4pt}
\begin{tabular}{lc}
\hline
Case  & Final $\lVert e_{xy}\rVert$ [m] \\
\hline
I-A CLF-QP, nominal  & 0.0002  \\
I-B CLF-QP, $\sin(2t)$  & 18.2115  \\
II-A RCLF-QP, $\sin(2t)$  & 3.7456  \\
II-B RCLF-QP, $0.1t + 2$  & 3.4577  \\
II-C RCLF-QP, $0.1t^2+3$  & 1.6254  \\
II-D RCLF-QP, $0.1e^{0.1t}+3$  & 4.8510  \\
\hline
\end{tabular}
\end{table}

%% file: Sections/Conclusion.tex
\vspace{-0.25cm}
This paper presented an RCLF-QP framework for nonlinear AGVs under EU-FDI attacks. By incorporating an adaptive compensation term into the CLF condition, the proposed controller mitigates unknown and potentially unbounded C2A attacks using local measurements without requiring prior attack bounds. Theoretical analysis establishes UUB tracking errors under a broad class of time-varying unbounded attacks, while simulations demonstrate improved resilience and tracking performance over the conventional CLF-QP controller.
